\documentclass[
    reprint,
    amsmath,amssymb,
    aps,
    pra,
    floatfix,
    superscriptaddress,
]{revtex4-2}

\usepackage{graphicx}
\usepackage{bm}
\usepackage{dcolumn}
\usepackage{hyperref}
\hypersetup{colorlinks=true,linkcolor=blue,citecolor=blue,urlcolor=blue}

\renewcommand{\Re}{\mathrm{Re}}
\renewcommand{\Im}{\mathrm{Im}}

\begin{document}

\title{Chemical potential, Noether currents and pressure of quantum droplets}

\author{Enrique Calderoli}
\email{enrique.calderoli@gmail.com}
\affiliation{Instituto de F\'{\i}sica, Universidade Federal do Rio Grande do Sul, Porto Alegre-RS, 91501-970, Brasil}
\affiliation{Departamento de Psiquiatria, Universidade Federal do Rio Grande do Sul, Porto Alegre-RS, 90035-903, Brasil}

\author{Gerardo Mart\'{\i}nez}
\email{martinez@if.ufrgs.br} 
\affiliation{Instituto de F\'{\i}sica, Universidade Federal do Rio Grande do Sul, Porto Alegre-RS, 91501-970, Brasil}

\date{\today}

\begin{abstract}
Self-bound quantum droplets are stabilized beyond the mean-field approximation by the Lee-Huang-Yang (LHY) quantum-fluctuation correction. In the mean-field-unstable droplet regime, LHY calculations produce unphysical complex values or unstable phonon modes, typically resolved via two non-equivalent implementations of Petrov's prescription: omitting unstable modes from numerical quadrature or retaining the real part after analytic continuation. Using real-time simulations of one-dimensional homonuclear and heteronuclear binary bosonic mixtures benchmarked against the exact equation of state in the stable regime, we quantify both implementations' accuracy for the local chemical potential, Noether currents, and local pressure. The two implementations differ systematically from the LHY chemical potential by 17\% to 20\%—about 30 times larger than the discarded imaginary part, which persists at equilibrium. Local pressure remains negative, follows equation-of-state density scaling, and oscillates at the breathing-mode period, demonstrating an implementation-dependent systematic error alongside a numerically fiducial evaluation scheme.
\end{abstract}

\maketitle

\section{Introduction}\label{sec:intro}

Ultradilute quantum droplets in binary Bose mixtures are self-bound states stabilized by the balance between attractive mean-field interactions and the repulsive Lee--Huang-Yang (LHY) correction arising from quantum fluctuations \cite{Petrov2015,PetrovAstrakharchik2016}. The mechanism, first identified by Petrov \cite{Petrov2015} in 3D, has been experimentally observed in $^{39}$K mixtures \cite{Cabrera2018,Cheiney2018,Semeghini2018}, among others, and is predicted to survive in lower dimensions, where the LHY correction acquires a qualitatively different scaling, and, in the case of one dimension, it has the opposite sign~\cite{PetrovAstrakharchik2016,Astrakharchik2018,Tylutki2020}.

The dynamics of quantum droplets are commonly studied by extended Gross-Pitaevskii equations (eGPEs), which include an extra term from the LHY contribution to the chemical potential of the system. Most analytical expressions for this term are  found through approximations whose validity is either restricted to a small zone of the phase diagram or acquired an imaginary part at low momenta in one branch of the excitations \cite{Englezos2025}. In particular, no closed analytical expression exists for heteronuclear quantum droplets.


In this work, we use the data set reported in \cite{Calderoli2026} to assess the precision of different computations of the local chemical potential. In particular, we analyze how accurately the tanh--sinh quadrature implementation of the LHY integral used in our simulations matches an exact closed form in the stable regime where the latter exists and is real-valued. This matter is assessed in the three regions of the parameter space found in \cite{Calderoli2026}: (i) where it does not lead to droplet formation; (ii) where it readily leads to droplet formation but requires long timescales to reach droplet equilibration; and (iii) where it rapidly leads to droplet equilibration.

We extend the analysis from Ref. \cite{Calderoli2026} regarding the impacts of heteronuclearity, interaction strength, and initial conditions on the thermodynamic pressure $P(x,t)$ and the Noether currents $j_\sigma(x,t)$ within the simulated lattice. Specifically, we integrate both analyses, examining not only how the aforementioned parameters dictate the one-dimensional dynamical evolution of the droplets, but also how the finite numerical error—arising from discretization and the chosen integration scheme—propagates into the pressure. In particular, we ask:
(A) Does the discrete simulation result satisfy the continuity equation $\partial_t n_\sigma + \partial_x j_\sigma = 0$, and, if so, with what degree of precision?
(B) How does the accuracy of the LHY closure—which depends on the specific prescription adopted—propagate into the local pressure $P$, which is constructed algebraically from the chemical potentials, local densities, and the LHY energy density?

The first question serves as a consistency check between the density results (presented in \cite{Calderoli2026}) and the current output of the simulation without relying on any analytical formula; this tests the discretization procedure upon which the simulation is based. The second question quantifies how the local pressure inherits a prescription-dependent accuracy from other parameters and, consequently, how well its evolution can be inferred beyond the simulated time scale.

The remainder of the paper is organized as follows. Section \ref{sec:theory} reviews the theoretical foundations of this analysis: the two-component extended Gross--Pitaevskii equations, the Bogoliubov LHY integral, and two common closed-form expressions for the LHY-contribution to the chemical potential. Section \ref{sec:methods} describes the simulation algorithm and the tanh--sinh quadrature used to evaluate the quasi-momentum integrals, and the numerically stable evaluation of the LHY energy density and local pressure. It also presents the set of parameter combinations investigated and defines the physical categories used afterward to interpret the data. Section \ref{sec:chemical-potential-results} presents the results for the accuracy of the different implementations of chemical potentials and the consequences they have for the simulations of heteronuclear droplets. Section \ref{sec:currents-pressure-results} presents how the physical parameters influence the activity currents and pressure equilibrium for formed and equilibrated droplets, as well as the continuity-equation verification, the species-current locking results, and the propagation of the prescription noise to the local pressure. The conclusions are outlined in Section \ref{sec:conclusions}. Appendix \ref{sec:tanh-sinh-details} describes in detail the numerical quadrature used to integrate the LHY contributions to the chemical potentials and energy densities in quasi-momentum space.

\section{Theoretical Framework}\label{sec:theory}

In one dimension, the contribution of LHY to the chemical potential scales as $\sqrt{n}$, where $n$ is the local atomic density, rather than $n^{3/2}$ and, crucially, is attractive rather than repulsive, as shown by Petrov and Astrakharchik~\cite{PetrovAstrakharchik2016} (which will be referred to as ``PA" in the following). The self-bound liquid therefore arises from the competition between a repulsive residual mean field and the attractive LHY term, and it exists within the stable mean-field window $\vert U_3\vert \le \sqrt{U_1 U_2}$~\cite{PetrovAstrakharchik2016,Englezos2025}, where $U_1$ and $U_2$ are the intraspecies coupling strengths representing the self-interaction of the two atomic species, and $U_3$ is the interspecies coupling strength representing the mutual interaction between the two condensates. Closed-form expressions for the LHY chemical potential are available in the symmetric homonuclear limit $U_1=U_2\equiv U$, $m_1=m_2\equiv m$, evaluated at the mean-field stability boundary $U_3^2=U_1U_2$~\cite{PetrovAstrakharchik2016}. More recently, Englezos, Schmelcher and Mistakidis~\cite{Englezos2025} (which will be referred to as ``ESM" in the following) derived an exact closed-form expression for the LHY chemical potential valid for homonuclear mixtures with arbitrary intraspecies couplings $U_1$, $U_2$ and arbitrary interspecies couplings $U_3$ across the entire mean-field stability regime.

The closed form of the ESM is precisely valued in real terms on the stable mean-field window that hosts the one-dimensional liquid. Outside that window, $|U_3|>\sqrt{U_1U_2}$ or, equivalently, $p \equiv 4(U_3^2-U_1U_2)\,n_1 n_2/(U_1 n_1+U_2 n_2)^2>0$, using the $p$ parameter introduced by ESM, it acquires a non-vanishing imaginary part, reflecting the dynamical instability of the Bogoliubov spectrum at small wavenumbers $k$, where the lower branch $\omega_-^2$ of the dispersion relation becomes negative~\cite{Petrov2015,PetrovAstrakharchik2016}. However, a substantial part of the one-dimensional literature operates at or beyond this attractive threshold, importing the three-dimensional droplet condition~\cite{Englezos2025}, and there the standard practical treatment is the Petrov prescription: retain the real part and discard the imaginary part, on the grounds that the associated instability growth is slow compared with the relevant dynamics; and in three dimensions, slower than competing loss channels such as three-body recombinations~\cite{Petrov2015,Englezos2025}. Whether this treatment is quantitatively adequate in one dimension has been explicitly posed as an open question in~\cite{Englezos2025}.

However, little is known about the accuracy costs the Petrov prescription imposes and how they might differ in an analytic implementation and in a numerical implementation. Most analytical studies evaluate the closed analytical expression and retain its real part. We term this implementation the analytic Petrov prescription (APP). Meanwhile, most numerical schemes use quadratures to integrate the Bogoliubov dispersion relation and skip integrand contributions at the wavenumbers where the lower branch is imaginary. We refer to this implementation as the numerical Petrov prescription (NPP). It is obvious that, in general, these methods do not yield the same real numbers, but this difference has not been systematically quantified. In the Subsections below, we outline the precise analytical frameworks of each of these topics.

\subsection{Extended Gross--Pitaevskii equations}\label{sec:theory:extended-gp-equation}

We consider a Bose--Bose mixture of two bosonic components $\sigma \in \{1,2\}$ with effective masses $m_\sigma$ confined to a one-dimensional geometry. The system can be homonuclear ($m_1 = m_2$) or heteronuclear ($m_1 \neq m_2$). We work in units where $\hbar=1$. The order parameters $\Psi_\sigma$ evolve according to the eGPEs \cite{Petrov2015,PetrovAstrakharchik2016}
\begin{equation}
\label{eq:egpe1} 
i\frac{\partial \Psi_{1}}{\partial t}  = \left(\frac{-\partial_{x}^2}{2m_{1}} + U_{1} |\Psi_{1}|^2 + U_{3} |\Psi_{2}|^2 + \mu^{\mathrm{LHY}}_1 \right)\Psi_{1},
\end{equation}

\begin{equation}
\label{eq:egpe2}
i\frac{\partial \Psi_{2}}{\partial t} = \left(\frac{-\partial_{x}^2}{2m_{2}} + U_2 |\Psi_2|^2 + U_3 |\Psi_{1}|^2 + \mu^{\mathrm{LHY}}_2 \right)\Psi_2,
\end{equation}
where $\mu^{\mathrm{LHY}}_\sigma$ is the local contribution of LHY to the chemical potential, discussed below. We define 
\[\delta U \equiv U_3 + \sqrt{U_1U_2}\] which is negative in the mean-field unstable regime with attractive interspecies coupling, namely: $U_3<0$, $|U_3|>\sqrt{U_1U_2}$ and positive throughout the mean-field stable window theoretically predicted to host the one-dimensional liquid.

To discretize the continuous versions of the eGPEs above, we employ a 1D tight-binding model, which yields the following finite-difference equation:
\begin{align}\label{eq:TB}
i\frac{\psi_{i,\sigma}^{n+1} - \psi_{i,\sigma}^n}{\Delta t} = -J_{\sigma}\Bigl(\psi_{i+1,\sigma}^n + \psi_{i-1,\sigma}^n\Bigr) 
\qquad\qquad \nonumber \\
+ \,\ \Bigl(U_{\sigma}|\psi_{i,\sigma}^n|^2 + U_{3}|\psi_{i,\bar\sigma}^n|^2 + \mu^{\text{LHY},n}_{i,\sigma}\Bigr)\psi_{i,\sigma}^n \,,
\end{align}
\noindent
where $\psi_{i,\sigma}^n$ is the Wannier wave function for condensate $\sigma (=1,2)$ at the $i$-th lattice site at the $n$-th timestep. $J_{\sigma}$ represents the hopping term for the condensates. The hopping $J_1$ of species $1$ sets the energy scale; in these units the kinetic energy of the mode $k$ for species $\sigma$ is $\varepsilon_{k,\sigma}^{(0)} = k^2/(2m_\sigma)$. Similarly, $\mu_{i,\sigma}^{\text{LHY},n}$ is the chemical potential contribution due to the LHY correction for condensate $\sigma$, evaluated numerically at the site $i$ and at time $n$. 

The contribution of LHY to the chemical potential of species $\sigma$ is derived as the functional derivative of the energy density of LHY $\varepsilon^{\mathrm{LHY}}$ with respect to $n_\sigma$ \cite{PetrovAstrakharchik2016,Englezos2025}, with the energy density of LHY given by the zero-point contribution of the Bogoliubov spectrum,
\begin{equation}
\label{eq:elhy}
\varepsilon^{\mathrm{LHY}} = \frac{1}{2}\int \frac{dk}{2\pi} \big(\omega_{+} + \omega_{-} - \tilde\omega_{+} - \tilde\omega_{-}\big),
\end{equation}
where $\omega_\pm$ are the two Bogoliubov branches and $\tilde\omega_\pm$ denote the corresponding counter-terms that render the integral ultraviolet convergence \cite{Calderoli2026}. The chemical-potential contribution is thus
\begin{equation}
\label{eq:mulhy-integral}
\mu^{\mathrm{LHY}}_\sigma = \int_0^\infty \frac{dk}{2\pi} \Bigg(\frac{\partial \omega_{+}}{\partial n_\sigma} + \frac{\partial \omega_{-}}{\partial n_\sigma} - U_\sigma \Bigg).
\end{equation}
The two Bogoliubov branches of the mixture are~\cite{Englezos2025}
\begin{equation}
\omega_\pm^2 = \frac{1}{2}\left(\epsilon_1^2 + \epsilon_2^2 \pm R\right),
\label{eq:bogo-branches}
\end{equation}
with single-species dispersions
\begin{equation}\epsilon_\sigma^2 = \frac{k^2}{2m_\sigma}\!\left(\frac{k^2}{2m_\sigma} + 2U_\sigma n_\sigma\right)
\label{eq:bogo-energies}
\end{equation}
and
\begin{equation}
R = \sqrt{\left(\epsilon_1^2-\epsilon_2^2\right)^2 + \frac{4\,U_3^2\, n_1 n_2\, k^4}{m_1 m_2}}\,.
\label{eq:bogo-R}
\end{equation}
For $U_3^2 \le U_1U_2$ both branches satisfy $\omega_\pm^2 \ge 0$ for all $k$ and the integral~\eqref{eq:mulhy-integral} is real-valued. For $U_3^2 > U_1U_2$ there is a range of low $k$ over which $\omega_-^2<0$ and $\omega_-$ become imaginary; the integral~\eqref{eq:mulhy-integral} then takes on a complex value.

\subsection{Petrov--Astrakharchik forms}\label{sec:theory:pa-form}

At the mean-field stability boundary $U_3^2=U_1U_2$, Petrov and Astrakharchik~\cite{PetrovAstrakharchik2016} derived the LHY term of the original one-dimensional eGPEs for arbitrary intraspecies couplings,
\begin{equation}
\mu^{\mathrm{PA}}_{\mathrm{LHY},\sigma}(n_1,n_2)
  = -\frac{U_\sigma\sqrt{m}}{\pi}\,\sqrt{U_1 n_1 + U_2 n_2}\,,
\label{eq:PA-boundary}
\end{equation}
in which $U_3$ does not appear explicitly because the interspecies coupling has been eliminated through the boundary condition. In the fully symmetric limit $U_1=U_2\equiv U$, $n_1=n_2\equiv n$, Eq.~\eqref{eq:PA-boundary} reduces to the familiar
\begin{equation}
\mu^{\mathrm{PA}}_{\mathrm{LHY}}(n) = -\frac{\sqrt{2mU^3 n}}{\pi}\,.
\label{eq:PA-symmetric}
\end{equation}
Using a per-species substitution of the symmetric form, using each species' own intraspecies coupling, effective mass, and density, it becomes
\begin{equation}
\mu^{\mathrm{PA}}_{\mathrm{LHY},\sigma}(n_\sigma)
  = -\frac{\sqrt{2\,m_\sigma U_\sigma^3\, n_\sigma}}{\pi}\,.
\label{eq:PA-per-species}
\end{equation}
Eq.~\eqref{eq:PA-per-species} serves as a rough approximation outside the strict symmetric limit, its precision being defined by the degree to which the interactions within the species differ. The residual against the simulation is itself a diagnostic of asymmetry.

\subsection{ESM closed-form expression}\label{sec:theory:esm-form}

For arbitrary homonuclear mixtures ($m_1 = m_2 \equiv m$, arbitrary $U_1, U_2, U_3$), Englezos, Schmelcher, and Mistakidis (ESM) \cite{Englezos2025} derived an exact closed expression by evaluating the Bogoliubov integral analytically. Defining
\begin{equation}
\label{eq:pdef}
p \equiv \frac{4(U_3^2 - U_1 U_2)\, n_1 n_2}{(U_1 n_1 + U_2 n_2)^2},
\end{equation}
the LHY energy density (Eq. (12) of Ref. \cite{Englezos2025}) is given by
\begin{equation}
\label{eq:englezos-energy}
\varepsilon_{\mathrm{LHY}} = \frac{\sqrt{m}\, (U_1 n_1 + U_2 n_2)^{3/2}} {2\pi}\, I(p),
\end{equation}
with the master function given by
\begin{equation}
\label{eq:Ip}
I(p) = -\frac{\sqrt 2}{3}\bigl[(1 - \sqrt{p+1})^{3/2} + (1 + \sqrt{p+1})^{3/2}\bigr].
\end{equation}
The chemical potential contribution of species $\sigma \,\,\,(\bar\sigma\neq\sigma)$ then is (Eqs. (15) and (16) of Ref. \cite{Englezos2025})
\begin{align}
\label{eq:englezos-mu}
\mu_{\mathrm{LHY},\sigma}^{\mathrm{ESM}} &= \frac{3\, U_\sigma\, \sqrt{m(U_1 n_1 + U_2 n_2)}}{4\pi}\, I(p) \nonumber\\
&\;+ \frac{\sqrt m\, (U_1 n_1 + U_2 n_2)^{3/2}}{2\pi}\, \frac{dI}{dp}\frac{\partial p}{\partial n_\sigma},
\end{align}
with
\begin{align}
\frac{dI}{dp} &= \frac{\sqrt 2 \bigl(\sqrt{1 - \sqrt{p+1}} - \sqrt{1 + \sqrt{p+1}}\bigr)}{4\sqrt{p+1}}, \label{derivativeofI}\\
\frac{\partial p}{\partial n_\sigma} &= \frac{4 n_{\bar\sigma}(U_1 U_2 - U_3^2) (U_\sigma n_\sigma - U_{\bar\sigma} n_{\bar\sigma})} {(U_1 n_1 + U_2 n_2)^3}.
\end{align}
By construction, $-1 \le p \le 0$ in the stable mean-field regime, where the auxiliary function $I(p)$ is real; $p>0$ in the mean-field unstable regime, where the factor $(1-\sqrt{p+1})^{3/2}$ in $I(p)$ becomes complex.

\subsection{Complex LHY and the Petrov prescription}\label{sec:theory:petrov-prescription}

For $p>0$ the factor $1-\sqrt{p+1}$ is negative, and the evaluation of the principal-branch of $I(p)$ produces the following result.
\begin{align}
\operatorname{Re}[I(p)] &= -\frac{\sqrt{2}}{3}
  \bigl(1+\sqrt{p+1}\bigr)^{3/2}, \label{eq:ReI}\\
\operatorname{Im}[I(p)] &= +\frac{\sqrt{2}}{3}
  \bigl(\sqrt{p+1}-1\bigr)^{3/2}, \label{eq:ImI}
\end{align}
with the sign of Eq.~\eqref{eq:ImI} reversed on the opposite branch. The derivative $dI/dp$ in Eq.~\eqref{derivativeofI} likewise acquires an imaginary part for $p>0$, since $\sqrt{1-\sqrt{p+1}}$ becomes imaginary. The imaginary part reflects the dynamical instability of the lower Bogoliubov branch; in one dimension, it is a physical long-wavelength modulational instability of the homogeneous mixture, the same mechanism that seeds localization in mean-field unstable cases, rather than a collapse precursor. The standard Petrov prescription~\cite{Petrov2015} discards it, retaining only the real part of the LHY contribution. Two distinct implementations of this prescription appear in the literature:
\begin{itemize}
\item Analytic Petrov Prescription (APP): Evaluate \eqref{eq:englezos-mu} directly using the principal branch of $I(p)$ and $dI/dp$, and take the real parts. The $k$ range corresponding to the instability contributes a specific nonzero real number through $\Re[I(p)]$ and $\Re\left[\frac{dI}{dp}\right]$.
\item Numerical Petrov Prescription (NPP): Evaluate \eqref{eq:mulhy-integral} by numerical quadrature, skipping integrand
contributions at the wavenumbers where $\omega_{-}^2 < 0$ (that is, where the integrand would otherwise be complex). The $k$ range corresponding to the instability does not contribute anything.
\end{itemize}
Both implementations produce real-valued chemical potentials. They are not, in general, the same real-valued chemical potential: they differ by the real-part contribution of the integrand on the unstable range $k$ that the NPP sets to zero. 

\subsection{Lattice currents and local pressure}\label{sec:theory:currents}

The spatial discretization underlying Eqs. \eqref{eq:egpe1} and \eqref{eq:egpe2} is that of a tight-binding lattice with nearest-neighbor hopping. The corresponding U(1) Noether current at the right edge of site $i$ is
\begin{equation}
\label{eq:current}
j_\sigma(i, t) = 2 J_\sigma\, \Im[\Psi_\sigma^*(i, t)\,\Psi_\sigma(i+1, t)],
\end{equation}
where $J_\sigma$ is the hopping amplitude of species $\sigma$. Together with the local density $n_\sigma(i, t) = |\Psi_\sigma(i,t)|^2$, the
current satisfies the discrete continuity equation
\begin{equation}
\label{eq:continuity}
\partial_t n_\sigma(i, t) + \big[j_\sigma(i, t) - j_\sigma(i-1, t)\big] = 0,
\end{equation}
which is a direct consequence of the equations of motion for $\Psi_\sigma$ and is independent of the LHY closure. As such, Eq.~\eqref{eq:continuity} can serve as a consistency check between the density and current outputs of the simulation without relying on analytical formulas.

The thermodynamic local pressure is the Legendre transform of the bulk energy density with respect to the species densities,
\begin{equation}
P(x,t) = \mu_1(x,t)\,n_1(x,t) + \mu_2(x,t)\,n_2(x,t) - \varepsilon(x,t),
\label{eq:pressure}
\end{equation}
where $\varepsilon(x,t) = \varepsilon_{\mathrm{MF}}(n_1,n_2) + \varepsilon_{\mathrm{LHY}}(n_1,n_2)$ is the local energy density, the linear sum of the mean-field energy density and the LHY energy density, without gradient contributions. It is evaluated on the local densities, and $\mu_\sigma = \partial \varepsilon/\partial n_\sigma$ is the local chemical potential including the LHY contribution. For a self-bound liquid, the pressure vanishes at the saturation density by the self-binding condition, so the averaged pressure on the main (or ``bulk") region of the system serves as a local diagnostic of proximity to the equilibrium state. Because Eq.~\eqref{eq:pressure} is linear in $\mu_\sigma$ and in $\varepsilon$, a prescription ambiguity propagates as $\delta P = n_1\,\delta\mu_1 + n_2\,\delta\mu_2 - \delta\varepsilon_{\mathrm{LHY}}$; since $\mu_{\mathrm{LHY},\sigma} = \partial\varepsilon_{\mathrm{LHY}}/\partial n_\sigma$, the chemical-potential and energy-density shifts partially compensate, and the net systematic in $P$ is the difference between the NPP--APP of the full combination $\mu_1 n_1 + \mu_2 n_2 - \varepsilon_{\mathrm{LHY}}$. We quantify this propagation in Sec.~\ref{sec:currents-pressure-results} in light of the implementation discrepancy identified in Sec.~\ref{sec:chemical-potential-results}

\section{Numerical Methods and Parameters}\label{sec:methods}

Our simulation, described in detail in Ref.~\cite{Calderoli2026}, integrates the two eGPEs (1) and (2) on a 513-site one-dimensional spacing lattice $a=1$ using the Crank--Nicolson scheme and the Thomas algorithm with integration time step $\Delta t = 0.001$, in arbitrary units. The mean-field contribution at each site $i$ is calculated from the local densities $n_\sigma(i,t)$ as $\mu_{\mathrm{MF},\sigma}(i,t) = U_\sigma n_\sigma(i,t) + U_3\, n_{\bar\sigma}(i,t)$. The LHY contribution $\mu_{\mathrm{LHY},\sigma}(i,t)$ is calculated at each site and each time step by a tanh--sinh quadrature scheme described in Appendix \ref{sec:tanh-sinh-details}, using the two-mass Bogoliubov branches of Eqs.~\eqref{eq:bogo-branches}--\eqref{eq:bogo-R}. The data set sets $J_1 = 1$ and varies the values of $J_2$. The masses of both species are determined by $m_\sigma = 1/2J_\sigma$. 

The data set analyzed here is the 107-run set generated for Ref.~\cite{Calderoli2026}. The intraspecies coupling for species 1 is maintained at $U_1 = 0.9$ (in units of $J_1$), while the intraspecies coupling for species 2, $U_2$, and the interspecies coupling $U_3$ are allowed to vary, so that $\delta U \in [-0.30, +0.21]$, encompassing both the unstable mean-field regime ($\delta U<0$, equivalently $|U_3|>\sqrt{U_1U_2}$, $p>0$) and the stable mean-field regime ($\delta U>0$, $p<0$). Of the 107 parameter combinations, 63 are homonuclear ($m_1=m_2$) and the remaining 44 are heteronuclear. Within the homonuclear subset, 10 runs are mean-field stable (where the repulsive net mean-field term and the attractive LHY term compete) and 53 are mean-field unstable (where mean-field and LHY both converge toward binding). The work presented in~\cite{Calderoli2026} straddles both sides of the mean-field window to show that the LHY component, attractive throughout the sampled region of the parameter space, is the driving mechanism for droplet generation, according to its criteria for formation, with the MF term having a minor impact. 

Throughout Secs.~\ref{sec:chemical-potential-results} and~\ref{sec:currents-pressure-results} the records are stratified by the dynamical taxonomy of Ref.~\cite{Calderoli2026}. Each run is classified by the formation and equilibration criteria of that reference into one of three classes: never formed, formed but unequilibrated, and equilibrated. Within formed runs, every output time is assigned to a temporal stage by the per-run formation time $t_{\mathrm{form}}$: pre-formation ($t<t_{\mathrm{form}}$) and post-formation ($t\ge t_{\mathrm{form}}$). For equilibrated runs, the post-formation time is further divided into pre-equilibration ($t_{\mathrm{form}}\le t<t_{\mathrm{eq}}$) and post-equilibration ($t\ge t_{\mathrm{eq}}$), where $t_{\mathrm{eq}}$ represents the time at which the droplet was measured as having reached equilibrium. The five resulting populated strata (class, stage) and their record counts are reported in the next section. The pooled late-time statistics refer to $t\ge 0.7\,t_{\max}$.

The bulk region at each time is defined as the contiguous block of lattice sites around the global peak of the total density $n_{\mathrm{tot}}(i,t)=n_1(i,t)+n_2(i,t)$ in which $n_{\mathrm{tot}}(i,t)\ge 0.7\cdot\max_j n_{\mathrm{tot}}(j,t)$, $n_1(i,t)>10^{-20}$, and $n_2(i,t)>10^{-20}$. The local density approximation is most defensible inside this bulk region; restricting the comparison to it isolates the equation-of-state test from the more delicate behavior at the droplet surfaces. The bulk of the system is identified at each moment $t$, and the analytical formulas for the chemical potential are evaluated at each $t$ at each bulk site. After bulk-region selection, the data set contains 9,145,613 records of the form $(n_1, n_2, \mu_{\mathrm{sim},1}, \mu_{\mathrm{sim},2})$ in distinct (i,t) tuples (18,291,226 species-resolved values); of these, 5,875,122 are from homonuclear runs, whose late-time subset (4,936,890 species-resolved values, 429,860 in the mean-field stable regime and 4,507,030 in the unstable regime) forms the input for diagnostics against the exact ESM formula. The continuity-equation diagnostic uses the full merged density--current grid, which, across all 107 runs, adds up to over $1.99\times 10^{8}$ samples. 

For each bulk record we evaluate the chemical potential predicted by four expressions: (i) the pure mean-field expression $\mu_{\mathrm{MF},\sigma}$, serving as a baseline; (ii) the per-species Petrov--Astrakharchik formula~\eqref{eq:PA-per-species}; (iii) the real part of the ESM closed form~\eqref{eq:englezos-mu}---the APP of Sec.~\ref{sec:theory:petrov-prescription}; for heteronuclear runs we substitute the species' own mass $m_\sigma$ into the homonuclear expression, an approximation reported in Ref.~\cite{Englezos2025} in good agreement with direct numerical integration; and (iv) a corrected version of the special-case heteronuclear closed form given as Eq.~(18) of Ref.~\cite{Englezos2025}. The latter is derived under the decoupled, density-locked conditions $U_3=0$ and $U_2 n_2/U_1 n_1 = m_2/m_1$; as printed, its prefactor is inconsistent with the $U_3\to0$, density-locked limit of the exact homonuclear form (10)--(11) by a factor $3\sqrt{2}/2$, so we use the consistency-fixed form
\begin{equation}
\varepsilon^{(18\mathrm{c})}_{\mathrm{LHY}} = -\frac{m_1^2+m_2^2}{3\sqrt{2}\,\pi}\left(\frac{U_1 n_1}{m_1}+\frac{U_2 n_2}{m_2}\right)^{3/2},
\label{eq:eps18c}
\end{equation}
whose density derivative supplies the per-species chemical potential
\begin{equation}
\mu^{(18\mathrm{c})}_{\mathrm{LHY},\sigma} = -\frac{\bigl(m_1^2+m_2^2\bigr)U_\sigma}{2\sqrt{2}\,\pi\, m_\sigma}\sqrt{\frac{U_1 n_1}{m_1}+\frac{U_2 n_2}{m_2}}\,.
\label{eq:mu18c}
\end{equation}
No run in the data set satisfies the $U_3=0$ assumption ($|U_3|/\sqrt{U_1U_2}\in[0.78,1.42]$), so Eqs.~\eqref{eq:eps18c}--\eqref{eq:mu18c} are applied as an extrapolation; Sec.~\ref{sec:chemical-potential-results:heteronuclear-runs} characterizes how the residual grows with the difference between the actual bulk density ratio and the assumed ratio $U_1 m_2/(U_2 m_1)$.

For the homonuclear subset of runs, the closed form of the ESM gives the exact answer. We separately evaluate the complex-valued $\mu^{\mathrm{ESM}}_{\mathrm{LHY},\sigma}$ at each bulk record and compute (i) the absolute residual $|\mu_{\mathrm{sim}}-\operatorname{Re}\mu^{\mathrm{ESM}}|$, which in the mean-field stable regime is a pure quadrature-accuracy diagnostic and in the unstable regime is the systematic difference between the simulation's NPP and the analytic-continuation APP; and (ii) the modulus $|\operatorname{Im}\mu^{\mathrm{ESM}}|$, which quantifies the imaginary contribution the prescription discards. We stratify these diagnostics by the sign of $p$ to separate the stable ($p\le0$) and unstable ($p>0$) regimes of the mean-field.

The discrete continuity residual $r_\sigma(i,t)=\dot n_\sigma(i,t) + \bigl[\,j_\sigma(i,t)-j_\sigma(i-1,t)\,\bigr]$ is computed from the merged density and current samples using a centered finite-difference operator in time and a backward finite-difference operator in space. For the species lock analysis, we compute the spatial Pearson correlation $\rho\bigl[\,j_1(\cdot,t),\,j_2(\cdot,t)\,\bigr]$ across all lattice sites at each output time. The integrated current activity $C_\sigma(t)=\sum_i |j_\sigma(i,t)|\,\Delta x$ is fitted, per run and per stage window, by exponential decay toward a floor: whole-run fits are restricted to $t \ge 0.7t_{\text{max}}$, while per stage fits span the full stage window; in either case the floor is estimated as the median of the final 10\% of the fitted samples (at least three), the positive excess above it is fitted by linear regression in logarithmic scale, and fits with non-negative slope or fewer than 12 valid samples are rejected. For pressure analysis, we evaluate $P(i,t)$ as in Sec.~\ref{sec:theory:currents} at each bulk site and output time and accumulate, per run and per (class, stage) window, the signed pressure averaged by the bulk $\bar P_{\mathrm{bulk}}(t)$, its magnitude $\langle|P|\rangle_{\mathrm{bulk}}(t)$, and their mean and standard deviation within the window.

\section{Results for Chemical Potential}\label{sec:chemical-potential-results}

\subsection{Accuracy hierarchy across the data set}
\label{sec:chemical-potential-results:accuracy-hierarchy}

Table~\ref{tab:pooled} compares the four analytical expressions cited in Sec.~\ref{sec:methods} against the simulated local chemical potentials on the pooled late-time bulk records of all 107 runs, and the four expressions separate cleanly, spanning a factor of six in root mean square error (RMSE) between the best and the worst. The hierarchy is unambiguous: the pure mean-field expression completely fails, performing worse than predicting the mean of the dataset ($R^2_{\mathrm{id}}=-0.50$). This occurs because in the mean-field unstable regime the residual mean-field term is small by construction and the LHY contribution it omits is dominant. Every LHY-corrected expression reduces the error by at least a factor of three. Interestingly, the substitution per species Petrov-Astrakharchik, Eq.~\eqref{eq:PA-per-species}, is the most accurate pooled reference (RMSE $0.0118$), outperforming the real part of the exact closed ESM form (RMSE $0.0152$). The corrected decoupled-limit form trails both at the bottom, with RMSE $0.0257$.

\begin{table}[t]
\caption{\label{tab:pooled}%
Pooled late-time ($t \ge 0.7\,t_{\max}$) agreement between the simulated local chemical potential and the four analytical expressions of Sec.~\ref{sec:methods}, over all 107 runs and both species ($N = 7{,}185{,}312$ species-resolved bulk records). MAE is the mean absolute error, and $R^2_{\mathrm{id}}$ is computed against the identity line $\mu_{\mathrm{th}}=\mu_{\mathrm{sim}}$.}
\begin{center}
\begin{tabular}{lccc}
\hline\hline
Expression & RMSE & MAE & $R^2_{\mathrm{id}}$ \\
\hline
Mean field only                 & $0.0707$ & $0.0508$ & $-0.50$ \\
Per-species PA, Eq.~\eqref{eq:PA-per-species}         & $0.0118$ & $0.0074$ & $0.958$ \\
ESM (APP) form, Eq.~\eqref{eq:englezos-mu} & $0.0152$ & $0.0090$ & $0.930$ \\
Corrected Eq.~(18)              & $0.0257$ & $0.0149$ & $0.801$ \\
\hline\hline
\end{tabular}
\end{center}
\end{table}

That the empirical per-species substitution outranks the exact closed form is not a statement about the closed form itself; it is the first appearance of the implementation discrepancy quantified in Sec.~\ref{sec:chemical-potential-results:prescription-cost}. The simulated $\mu_\sigma$ is the mode-omitted quantity of the NPP, while the exact expression, evaluated as its real part, is the analytic continuation of the APP. The exact ESM form pays the NPP--APP systematic precisely where the records concentrate: in dense, formed, mean-field unstable droplets; an expression free of this conflict naturally overtakes it in accuracy. The corrected form of Eq.~(18) trails both LHY references for two fundamental reasons: first, it carries the fluctuations of two decoupled condensates, and by the convexity of the $n^{3/2}$ nonlinearity this costs a factor $1/\sqrt{2}$ of the LHY strength even in the symmetric homonuclear limit, an inherent $O(30\%)$ deficit. Second, the form is applied as an extrapolation, given that the data set violates its density-lock assumption, with no run approaching $U_3=0$; $|U_3|/\sqrt{U_1U_2}\in[0.78,1.42]$. The per-species PA errors are asymmetric, reflecting the fact that the parameter grid varies the mass and intraspecies coupling of species 2 while species 1 is held fixed.

\begin{figure}[t]
\includegraphics[width=\linewidth]{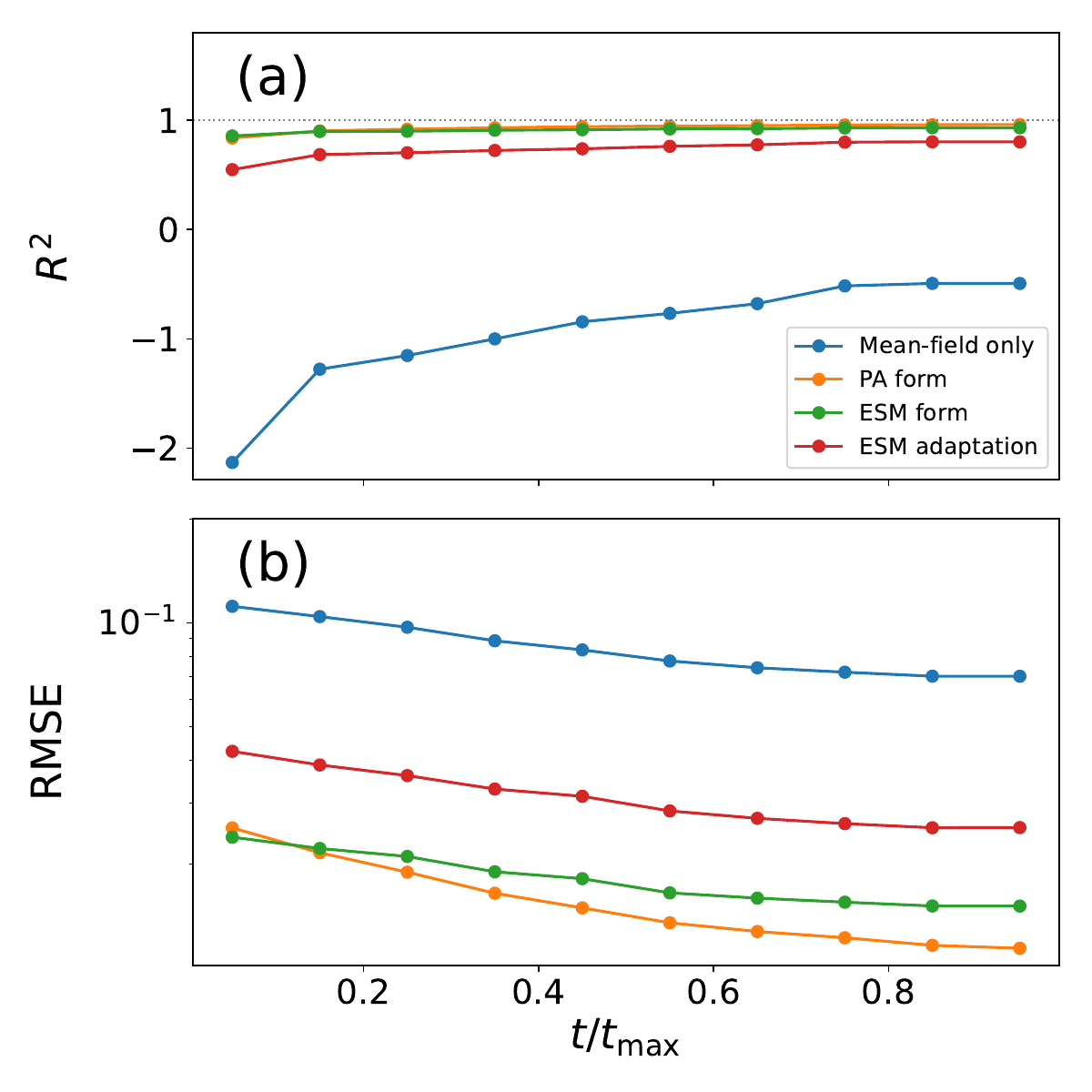}
\caption{\label{fig:timewindows} 
Quality of the four analytical expressions against the simulation in ten equal time windows (fractions of each run's duration), pooled over all 107 runs and both species. (a) Evolution of the quality of fit ($R^2$) against $\mu_{\text{sim}}=\mu_{\text{theory}}$ over time. (b) Evolution of the RMSE over time. All LHY-corrected expressions improve monotonically as droplets form and relax; the per-species PA and ESM curves cross after the first window, which contains the moment of droplet formation.}
\end{figure}

The equation of state derived from the extended Gross-Pitaevskii equation describes matured, quasi-homogeneous matter, a fact corroborated by the time-resolved comparison of its errors. Splitting the record of each run's duration into ten equal fractions, the accuracy of every LHY-corrected expression improves monotonically in time [Fig.~\ref{fig:timewindows}], roughly halving its RMSE between the first decile and the last (for example, the per-species PA RMSE falls from $0.0255$ in the first decile to $0.0114$ in the last). The pure mean-field error saturates around $0.070$, once again conveying its lack of relevant physics. The ordering between the two leading references inverts exactly once, because of the reason mentioned above and analyzed in Sec.~\ref{sec:chemical-potential-results:prescription-cost}: in the first decile, dominated by the diffuse pre-formation transient dynamics, the exact ESM closed form is the most accurate, while from the second decile onward, once formed droplets dominate the record count, the prescription cost is imposed, and the PA per-species substitution overtakes it in terms of accuracy.

Table~\ref{tab:strata} resolves the same comparison using the dynamical taxonomy of Ref.~\cite{Calderoli2026}. Of the 107 runs, 14 never form a droplet, 78 form without equilibrating, and 15 equilibrate. Formation is overwhelmingly immediate: all 15 equilibrated runs and 69 of the 78 formed-but-unequilibrated runs already satisfy the formation criteria at $t=0$, so the pre-formation transient is a small stratum of nine runs. The stratified ordering demonstrates that the dynamic outlined above can also be seen through the lens of formation events: when no droplet exists, which is the case for never-formed runs and the pre-formation transient, the exact closed form is the most accurate reference, and when a droplet exists, which is the case for the post-formation segment of runs, the PA per-species substitution outperforms the others across all three formed strata. Between the two equilibrated strata, the accuracies are essentially unchanged (PA RMSE $0.0145$ before versus $0.0148$ after equilibration). This shows that formation, not equilibration, is the event that reorganizes the equation-of-state comparison.

\begin{table}[t]
\caption{\label{tab:strata}%
RMSE of the four analytical expressions against the simulation, resolved by the (class, stage) strata of Ref.~\cite{Calderoli2026}. All output times within each stratum are included (both species); $N$ is the species-resolved record count and $n$ the number of contributing runs.}
\begin{center}
\small
\begin{tabular}{lrrcccc}
\hline\hline
Stratum & $N$ & $n$ & MF & PA & ESM & Eq.(24) \\
\hline
Never formed            & $7{,}662{,}110$ & 14 & $0.0307$ & $0.0058$ & $0.0056$ & $0.0094$ \\
pre-formation   & $6{,}758$       &  9 & $0.1543$ & $0.0519$ & $0.0250$ & $0.0476$ \\
post-formation  & $9{,}481{,}386$ & 78 & $0.1037$ & $0.0198$ & $0.0229$ & $0.0399$ \\
pre-equilibrium      & $785{,}190$     & 15 & $0.1098$ & $0.0145$ & $0.0203$ & $0.0308$ \\
post-equilibrium     & $355{,}782$     & 15 & $0.1099$ & $0.0148$ & $0.0198$ & $0.0299$ \\
\hline\hline
\end{tabular}
\end{center}
\end{table}

\begin{figure}[t]
\includegraphics[width=\linewidth]{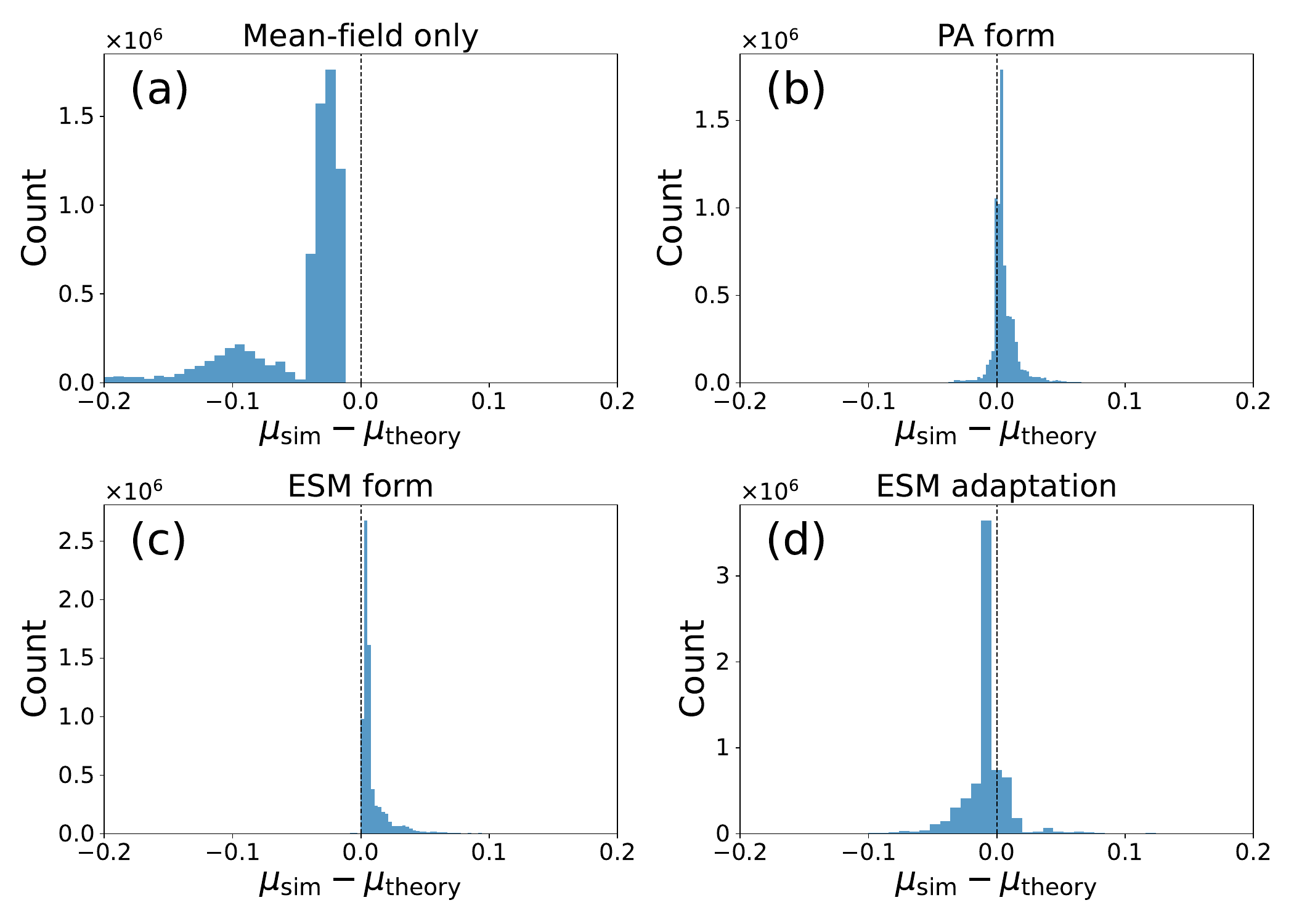}
\caption{\label{fig:residuals}%
Pooled late-time comparison of the four analytical expressions against the simulated local chemical potential (both species, all 107 runs). The mean-field-only panel illustrates the qualitative failure quantified in Table~\ref{tab:pooled}.}
\end{figure}

\subsection{Verification in the stable regime and the cost of the prescription}
\label{sec:chemical-potential-results:prescription-cost}

For the 63 homonuclear runs, the closed form of the ESM is exact, which turns the residual comparison into an absolute diagnostic whose meaning is dictated by the regime, rather than a ranking of different approximations. In the mean-field stable regime the two implementations of Sec.~\ref{sec:theory:petrov-prescription} coincide, so the residual can only measure the numerical pipeline; in the mean-field unstable regime they diverge, so the residual can only measure the prescription. The late-time homonuclear input comprises $4{,}936{,}890$ species-resolved records, of which $429{,}860$ lie in the stable mean-field regime ($p\le0$) and $4{,}507{,}030$ in the unstable regime ($p>0$).

In the stable regime, both implementations of Sec.~\ref{sec:theory:petrov-prescription} coincide, so the residual $|\mu_{\mathrm{sim}}-\mu^{\mathrm{ESM}}|$ is a pure end-to-end test of the production quadrature against an independent evaluation of the closed form. Eight of the ten stable runs pass this test at the $10^{-8}$ level across the entire droplet density range (per-run RMSE between $1.98\times10^{-8}$ and $4.07\times10^{-8}$, and relative residuals of order $2\times10^{-7}$ for formed droplets), verifying that the adaptive tanh--sinh evaluation presented in Appendix~\ref{sec:tanh-sinh-details} reproduces the exact equation of state. The two remaining stable runs sit exactly at the stability boundary $\delta U=0$ and show a qualitatively different residual: a constant absolute offset of $2.02\times10^{-6}$ (the mean absolute residual equals the maximum residual at the reported precision), identical between a densely formed run and a dilute never-formed one. This offset is a fully understood implementation artifact. At the boundary the lower branch degenerates to the free-particle dispersion $\omega_{-} = k^2/2m$, so the quadrature's regularity guard ($\omega_{-} < 10^{-10}$) excises the infrared strip $k<\sqrt{2m\times 10^{-10}}$, where the integrand approaches $-U_{\sigma}$. The excised strip contributes $U_{\sigma}\sqrt{2m\times 10^{-10}}/(2\pi)=2.03\times 10^{-6}$ for $U_{\sigma}=0.9$, density-independent, reproducing the observed value; for the other runs in the interior of the mean-field stable region, the regularity guard is inert, so the fixed $k_{\text{min}}$ serves as the only infrared cut, and the application of this limit to $k_{\min}\approx 1.5\times 10^{-7}$ yields $2.1\times 10^{-8}$, the level of the eight interior stable runs. Both stable-regime residual scales are therefore derived properties of the implementation, and even in the worst of them the residual remains at the relative $\sim 6\times10^{-5}$ level, far below any physical scale in the problem.

\begin{figure}[t]
\includegraphics[width=\linewidth]{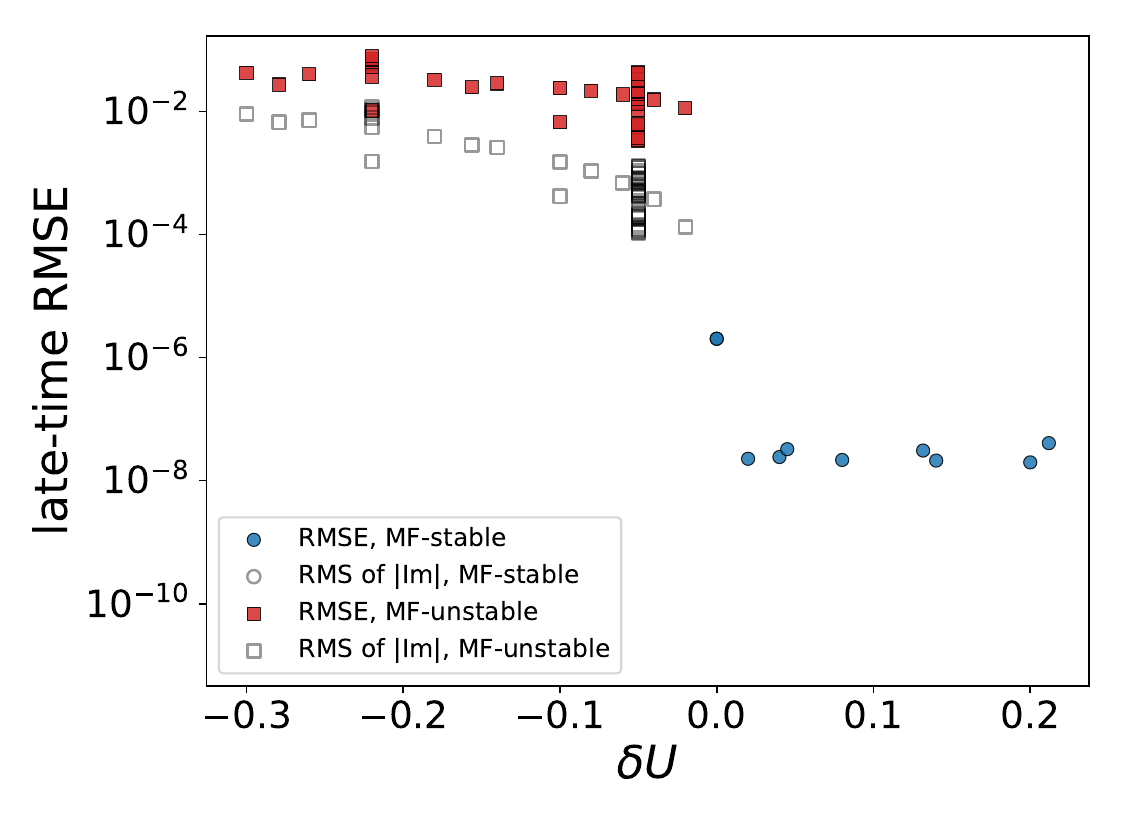}
\caption{\label{fig:eng-perrun}%
Root-mean-square implementation discrepancy $[\langle(\mu_{\mathrm{sim}}-\operatorname{Re}\mu^{\mathrm{ESM}})^{2}\rangle]^{1/2}$ and root-mean-square discarded imaginary part $[\langle(\operatorname{Im}\mu^{\mathrm{ESM}})^{2}\rangle]^{1/2}$, averaged over the late-time bulk records of both species, versus $\delta U$ for the 63 homonuclear runs. In the stable regime ($\delta U>0$) the residual is a pure quadrature diagnostic at the $10^{-8}$--$10^{-6}$ level; in the unstable regime it is the systematic NPP--APP difference.}
\end{figure}

In the mean-field unstable regime the same comparison measures the cost of the prescription choice. The APP and NPP procedures, sometimes referred to interchangeably in the literature as ``the Petrov prescription," produce LHY chemical potentials differing by a record-level median of $17.0\%$ (median $16.6\%$ per run across the 53 unstable homonuclear runs). The discrepancy is systematic, revealing a clear proportionality: the fitted relation between the two quantities is $\mu_{\mathrm{sim}} \simeq 0.84\, \operatorname{Re}\mu^{\mathrm{ESM}}$ with negligible intercept. This means that the mode-omitting NPP evaluation yields LHY chemical potentials of systematically smaller magnitude than the analytic continuation, representing weaker LHY attraction, in the same direction as the shift of the integrated energy budget discussed in Sec.~\ref{sec:currents-pressure-results:propagation-to-pressure}. For comparison, the imaginary part that both implementations discard has a median relative magnitude of only $0.51\%$, so the difference between the two procedures is a factor $\sim\!33$ larger than the quantity being discarded [Fig.~\ref{fig:eng-perrun}].

Table~\ref{tab:stage-eng} resolves the discrepancy by stratum in the MF-unstable regime. The relative median is remarkably stable, remaining in the $17$--$20\%$ band at every dynamical stage, from diffuse never-formed clouds through the transient to full equilibrium, while its absolute value grows with the bulk density and is largest, in absolute terms, exactly where the droplets are best formed (from $4.4\times10^{-3}$ in diffuse never-formed records to $1.9\times10^{-2}$ after equilibration). The prescription ambiguity is therefore not a transient of the violent early dynamics that relaxes away; rather, it is a property of the equation of state evaluated at droplet densities, and equilibration is not capable of significantly mitigating it. As such, any observable built on $\mu_\sigma$ in this regime inherits an implementation-defined systematic at the $20\%$ level of the LHY contribution, persisting into equilibrium.

\begin{table}[t]
\caption{\label{tab:stage-eng}%
Implementation discrepancy in the mean-field unstable regime, resolved by stratum (homonuclear runs, all output times within each stratum, both species). Columns: species-resolved record count, median absolute discrepancy, median relative discrepancy, and median relative magnitude of the discarded imaginary part.}
\begin{center}
\small
\begin{tabular}{lrccc}
\hline\hline
Stratum & $N$ &
$|\Delta\mu|$ &
$|\Delta\mu/\mu|$ &
$|\mathrm{Im}\,\mu/\mu|$ \\
\hline
Never formed           & $4{,}459{,}598$ & $4.4\times10^{-3}$ & $17.0\%$ & $0.52\%$ \\
pre-formation  & $6{,}498$       & $2.1\times10^{-2}$ & $19.3\%$ & $0.44\%$ \\
post-formation & $5{,}304{,}530$ & $1.0\times10^{-2}$ & $16.8\%$ & $0.51\%$ \\
pre-equilibrium     & $539{,}168$     & $2.0\times10^{-2}$ & $20.0\%$ & $0.66\%$ \\
post-equilibrium    & $236{,}978$     & $1.9\times10^{-2}$ & $19.9\%$ & $0.65\%$ \\
\hline\hline
\end{tabular}
\end{center}
\end{table}

\subsection{Heteronuclear mixtures and the corrected Eq.~(18)}\label{sec:chemical-potential-results:heteronuclear-runs}

For the 44 heteronuclear runs (mass ratios $m_2/m_1$ from $0.5$ to $3.0$ at four different interaction offsets $\delta U$) there is no standard reference, as there is no exact closed-form equation of state for genuinely mass-imbalanced mixtures. Therefore, the statistical comparison does not certify the accuracy of a given expression; it represents a survey of imperfect references. The per-species PA substitution we used here, which carries each species' own mass by construction, is taken as the reference, against which two ESM-derived alternatives are analyzed. The first is the ESM closed form with the species' own mass substituted into the homonuclear expression, reported in Ref.~\cite{Englezos2025} to agree with direct numerical integration to within a few percent. On this subset its median per-run RMSE is $0.0197$, against $0.0167$ for the per-species PA substitution; it is the more accurate of the two in 17 of the 44 runs. Although it has reasonable performance, it does not outperform the standard substitution. Both references degrade monotonically with mass asymmetry, by a factor of five to ten between $m_2/m_1 = 0.5$ and $3.0$. This shared degradation is the empirical measure of the equation-of-state gap a genuine heteronuclear closed form would have to cover.

\begin{figure}[t]
\includegraphics[width=\linewidth]{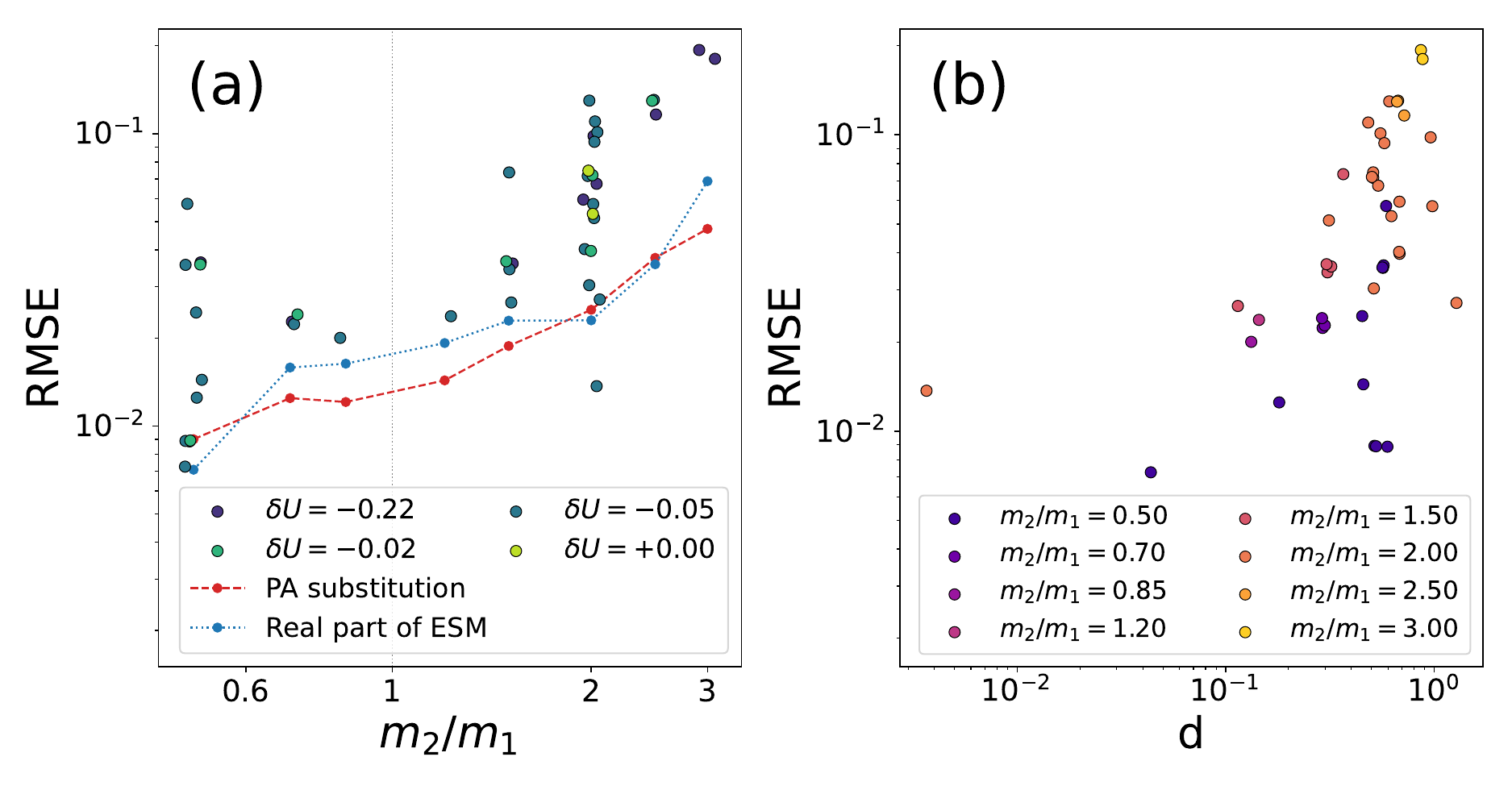}
\caption{\label{fig:eq18}%
Corrected Eq.~(18) diagnostic on the heteronuclear-by-mass runs. (a) RMSE versus mass ratio $m_2/m_1$, colored by the four discrete $\delta U$ values. The reference lines show the medians of the PA substitution for each species and the ESM form with mass substitution per mass-ratio bin. (b) Per-run RMSE versus the density-ratio distance $d = |\ln[(n_2/n_1)_{\mathrm{bulk}}/(U_1 m_2/U_2 m_1)]|$, colored by mass ratio. All four axes are in logarithmic scale.}
\end{figure}

The second reference is the corrected Eq.~(18) form of Sec.~\ref{sec:methods}, which presents a near-universal poor performance across the dataset. It is outperformed by the per-species PA substitution in 43 of the 44 runs, and it presents roughly $2.3$ times the per-species PA median per-run RMSE value. Its failure is explained by the reason cited above: the deviation of the actual bulk composition from the density-locked ratio assumed by its derivation. This deviation can be formalized as $d = |\ln[(n_2/n_1)_{\mathrm{bulk}}\,/\,(U_1 m_2/U_2 m_1)]|$, and the residual is correlated with $d$, with a Spearman's correlation coefficient $\rho=0.59$ and a $p$-value equal to $2.7\times10^{-5}$. The residual is also correlated with the mass asymmetry $|\ln(m_2/m_1)|$, which is plotted in Fig.~\ref{fig:eq18}, presenting a Spearman's correlation of $\rho=0.52$. The conclusion is that even with the consistency-fixed prefactor, the decoupled density-locked closed form is not competitive on a dataset in which neither of its assumptions is approached; its role here is that of an analytic anchor whose controlled degradation maps how far the simulated droplets sit from the $U_3\to0$, density-locked corner of parameter space. Across the full heteronuclear grid, the per-species PA substitution remains the best simple closed-form reference for the simulated equation of state.

\section{Results for Pressure and Currents}\label{sec:currents-pressure-results}

\subsection{Discrete continuity}\label{sec:currents-pressure-results:continuity}

\begin{figure}[t]
\includegraphics[width=0.8\linewidth]{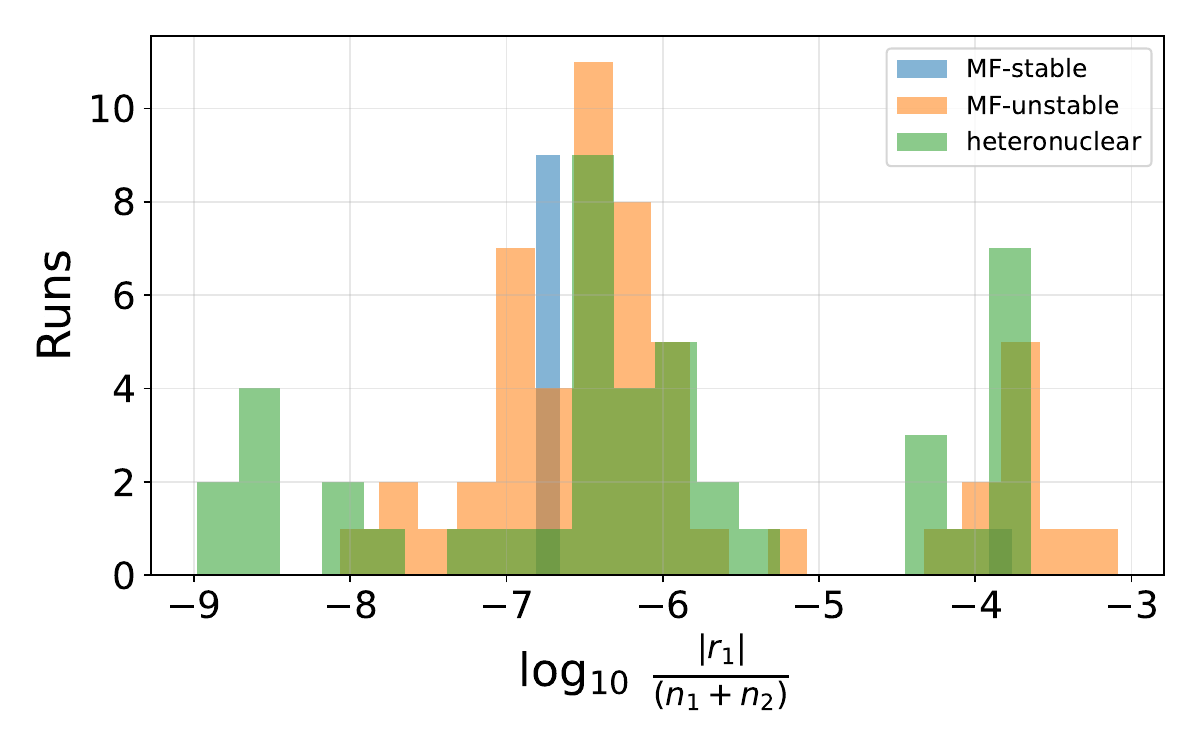}
\caption{\label{fig:continuity}%
Distribution of the per-run median of the absolute residual $|r_1|=\left\vert \partial_t n_1+\bigl[j_1(i,t)-j_1(i-1,t)\bigr]\right\vert$ for species 1 normalized by the local total density $n_1+n_2$ taken over all recorded samples. The dataset-wide median is $3.24\times10^{-7}$, and the heteronuclear tail, up to $1.39\times10^{-3}$, comes from runs whose window contains very dilute sites. }
\end{figure}

The lattice continuity relation of Sec.~\ref{sec:theory:currents} is an identity of the discretization, not of the physics, so its residual can measure only the internal consistency of the recorded densities and Noether currents. The entire dataset combines to almost $2\times 10^8$ (site,time) samples, and each species is recorded on a window of 150 sites to either side of its own initial position, so runs with initially separated components overlap on correspondingly fewer common sites. The per-run RMS of $\partial_t n_\sigma + \partial_x j_\sigma$ has median $1.14\times10^{-8}$, with a relative level of $3.24\times10^{-7}$ [Fig.~\ref{fig:continuity}]. A few heteronuclear runs reach relative residuals of $1.39\times10^{-3}$ on very dilute bulk sites, but the corresponding absolute residuals remain at $3.3\times10^{-6}$, indicating they are a small-denominator effect, not a consistency violation. The currents are therefore an independently verified channel: they are constructed from the wavefunction phases alone, involve no LHY closure, and reproduce the density evolution at the $10^{-7}$ relative level.

\subsection{Current activity and species locking}\label{sec:currents-pressure-results:current-locking}

\begin{figure}[t]
\includegraphics[width=\linewidth]{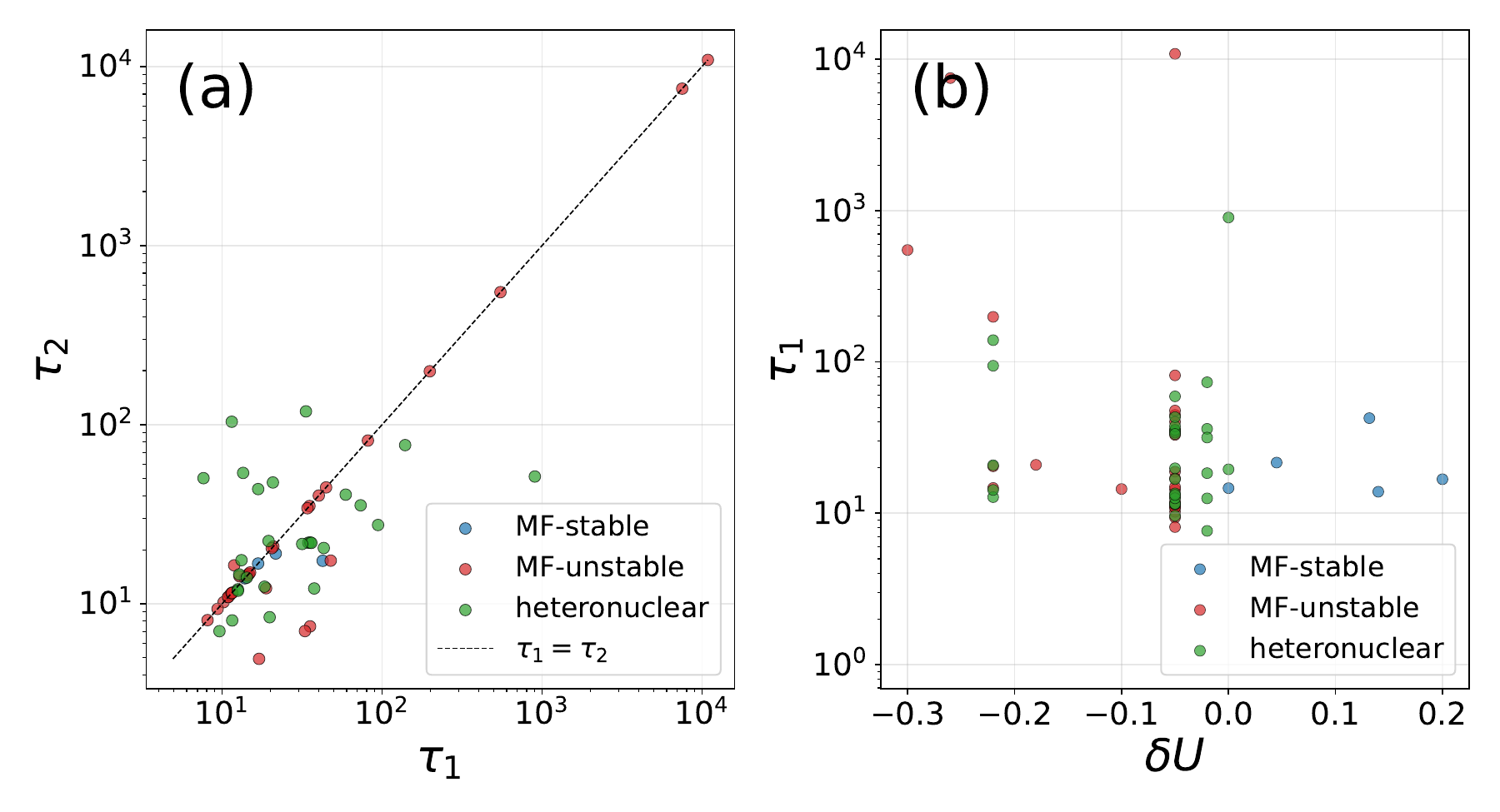}
\caption{\label{fig:activity}%
Relaxation-timescale diagnostics for the total current activity $C_\sigma(t)=\sum_i |j_\sigma(i,t)|\,\Delta x$. For every run the late-time window $t\ge 0.7\,t_{\max}$ of $C_\sigma(t)$ is fitted with $A_\sigma e^{-t/\tau_\sigma}+b_\sigma$: the baseline $b_\sigma$ is the median of $C_\sigma$ over the final $10\%$ of the window, and $\tau_\sigma$ follows from a linear regression of $\ln[C_\sigma(t)-b_\sigma]$ on $t$ over the points lying above the baseline. A fit is counted as converged when at least 12 points lie above the baseline and the regression slope is negative; this holds for 71--72 of the 107 runs, depending on the species, with median $r^2$ of the log-linear regression of $0.33$--$0.39$. The fitted $\tau$ are not robust because the post-formation activity oscillates at half the breathing period rather than decaying.}
\end{figure}

The bulk current activity $C_\sigma(t)$ rises from zero during the quench, peaks during the formation transient, and thereafter oscillates rather than decays. As a description of the whole dataset, a single-exponential model is poor, as it converges for barely two thirds of the runs, with median $r^2$ below $0.4$ for each species, and the fitted timescales are not robust [Fig.~\ref{fig:activity}]. The stage-resolved fits locate the failure precisely: exponential decay describes only the strata in which no droplet is present. Never-formed clouds relax essentially perfectly (their pressure-channel fits converge in 14 of 14 runs, with median $r^2=0.91$ over the full window), and the short pre-formation transient decays almost as cleanly with $r^2=0.77$. It is in the post-formation stratum that the median $r^2$ collapses to $\sim0.35$, and after equilibration essentially nothing decays at all. This means that a droplet is not a system approaching rest, but a bound object in sustained motion. What remains after formation is steady breathing: the detrended bulk activity is strongly periodic, and its period runs at half the breathing period, given that the activity $\sum_i |j_i|$ is rectified.

Cross-species locking, resolved by the spatial Pearson correlation $\rho[j_1,j_2](t)$ over the merged current window, is first and foremost a symmetry test, and the dataset satisfies it as well as floating-point arithmetic allows, because for co-located symmetric homonuclear preparations, the deviation of $\rho$ from unity never exceeds $4\times10^{-15}$ sample by sample, the rounding floor of the correlation itself, as it must be for species evolving under identical Hamiltonians from identical initial states. The interest lies in how this identity is broken, which occurs in two distinct ways. Asymmetric homonuclear preparations ($U_2\neq U_1$ or $N_2\neq N_1$) break this identity gradually, by developing genuinely different species dynamics, with per-run median deviations spanning $1.4\times10^{-4}$ to $1.2\times10^{-2}$ across the coupling-asymmetric preparations and $O(0.5)$ at $N_2/N_1\geq2$. Preparations with identical physical parameters but initial preparation break this identity more violently, as the system passes through a counterflow phase during the approach and merger process, and $\rho$ reaches $-0.972$ transiently.

\begin{figure}[t]
\includegraphics[width=\linewidth]{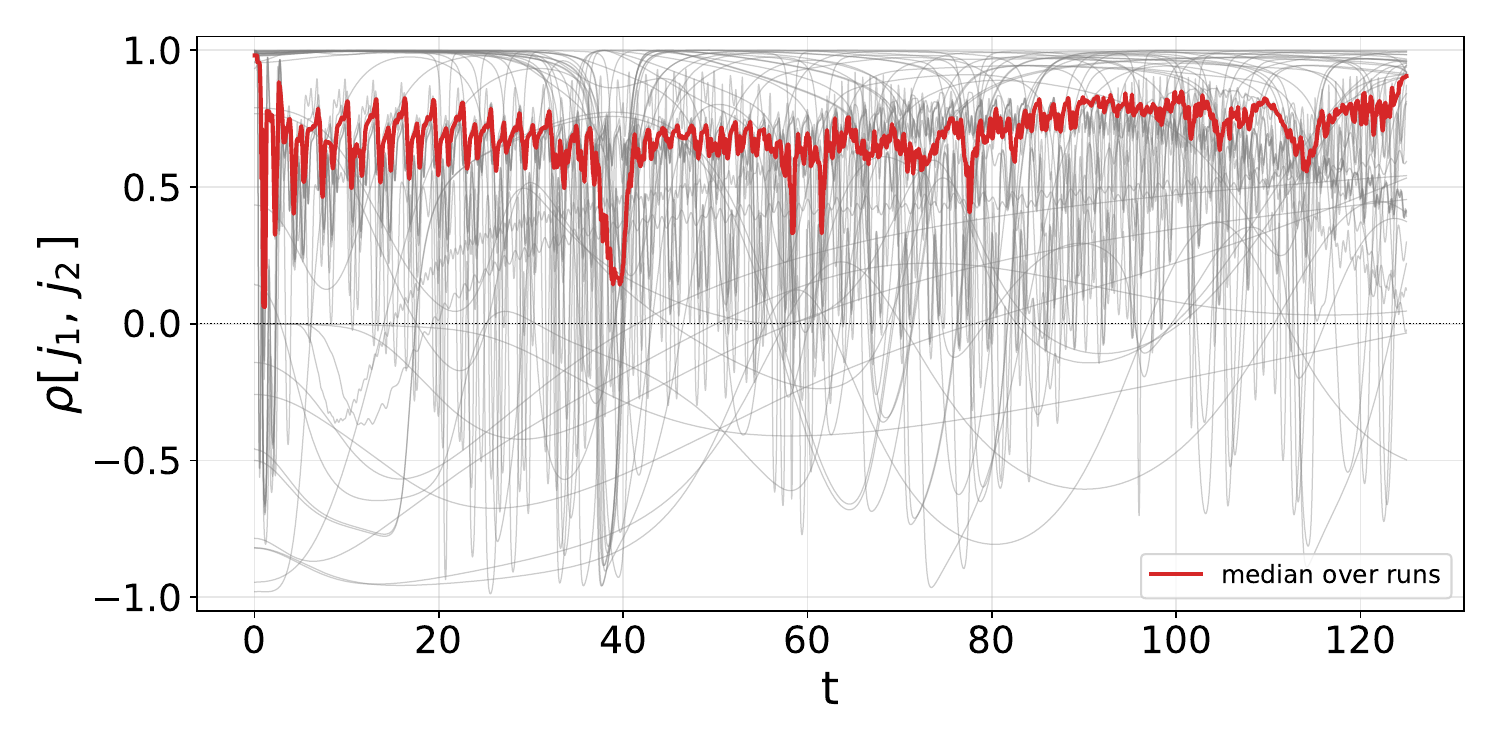}
\caption{\label{fig:locking}%
Spatial cross-species current correlation $\rho[j_1,j_2](t)$ for the heteronuclear runs. Co-located Gaussian preparations lock at $\rho\approx0.96$; separated preparations show counterflow ($\rho<0$) during approach and merger.}
\end{figure}

For the case of mass-asymmetric systems, perfect locking is not possible even in principle. As such, the 44 heteronuclear runs have partial locking, which is organized by a hierarchy of causes [Fig.~\ref{fig:locking}]. The geometry of the system takes precedence: co-located Gaussian preparations lock almost perfectly, at median $\rho=0.96$, while initially separated ones are counterflow-dominated (median $0.04$, with the most separated mass-asymmetric runs anticorrelated on median, $\rho$ down to $-0.64$). The per-run median across the entire dataset is $0.69$, and $18.9\%$ of all heteronuclear samples have $\rho<0$. The dynamical stage is the second most relevant factor. Along the taxonomy the stage medians are $0.99$ (pre-formation), $0.71$ (post-formation), $0.97$ (pre-equilibration), and $0.96$ (post-equilibration), with the two equilibrated heteronuclear runs at $0.96$--$0.97$ against a median of $0.69$ for the 42 unequilibrated ones. Mass-asymmetric droplets therefore approach, but do not reach, the locked flow of the symmetric mixture, and the unlocked flow that survives is not diffuse noise; rather, it is structured by spatial separation and transient strata.

\subsection{Bulk pressure of the corrected diagnostic}\label{sec:currents-pressure-results:bulk-pressure}

The local pressure, computed according to Eq.~\eqref{eq:pressure}, behaves just as the equation of state requires. $\bar P$ is negative in all 107 runs at late times (the final $30\%$ of the simulation). The dataset splits into two clean populations: never-formed runs approach the state of a zero-pressure free gas (median $-7.5\times10^{-5}$), while all 65 formed droplets with $N_1 = N_2=1$ (equilibrated and un-equilibrated) sustain a finite negative bulk pressure (median $-0.0068$ across the 65 such runs, and $-0.0078$ across the 15 equilibrated runs). The magnitude of this pressure is set by the equation-of-state density scale: across all 93 formed runs, $\log|\bar P|$ against $\log n_{\mathrm{peak}}^2$ correlate at $r=0.96$ (where $n_{\mathrm{peak}}$ indicates the peak combined atomic density $n=n_1 + n_2$ at the final snapshot); the densest preparation ($N=5$ at peak density $3.7$) reaches $\bar P=-0.45$. The negative sign of the pressure is expected, as the bulk region (the region of the cloud that we treat as the ``effective droplet") is defined down to $70\%$ of the instantaneous peak density, so it necessarily includes shoulder material below the saturation density, where the equation of state is under tension; a finite negative bulk mean is the LDA signature of a self-bound droplet sampled below and around saturation, not a numerical residue. 

\begin{table}[t]
\caption{\label{tab:pstrata}%
Bulk-pressure statistics by (class, stage) stratum: number of runs, across-run median of the stage-window mean $\bar P$ with interquartile range, and across-run median of the within-window standard deviation of $\bar P(t)$ (the oscillation amplitude). All output times within each stratum are included.}
\begin{center}
\small
\begin{tabular}{lrccc}
\hline\hline
Stratum & $n_{\mathrm{runs}}$ &
$\mathrm{med}\,\bar P$ & IQR of $\bar P$ &
$\mathrm{med}\,\sigma_{\bar P}$ \\
\hline
Never formed           & 14 & $-0.0011$ & $[-0.0018,-0.0003]$ & $0.0045$ \\
pre-formation  &  9 & $-0.0784$ & $[-0.0931,-0.0588]$ & $0.0026$ \\
post-formation & 78 & $-0.0087$ & $[-0.0216,-0.0045]$ & $0.0028$ \\
pre-equilibrium     & 15 & $-0.0082$ & $[-0.0102,-0.0076]$ & $0.0016$ \\
post-equilibrium    & 15 & $-0.0078$ & $[-0.0108,-0.0068]$ & $0.0009$ \\
\hline\hline
\end{tabular}
\end{center}
\end{table}

\begin{figure}[t]
\includegraphics[width=\linewidth]{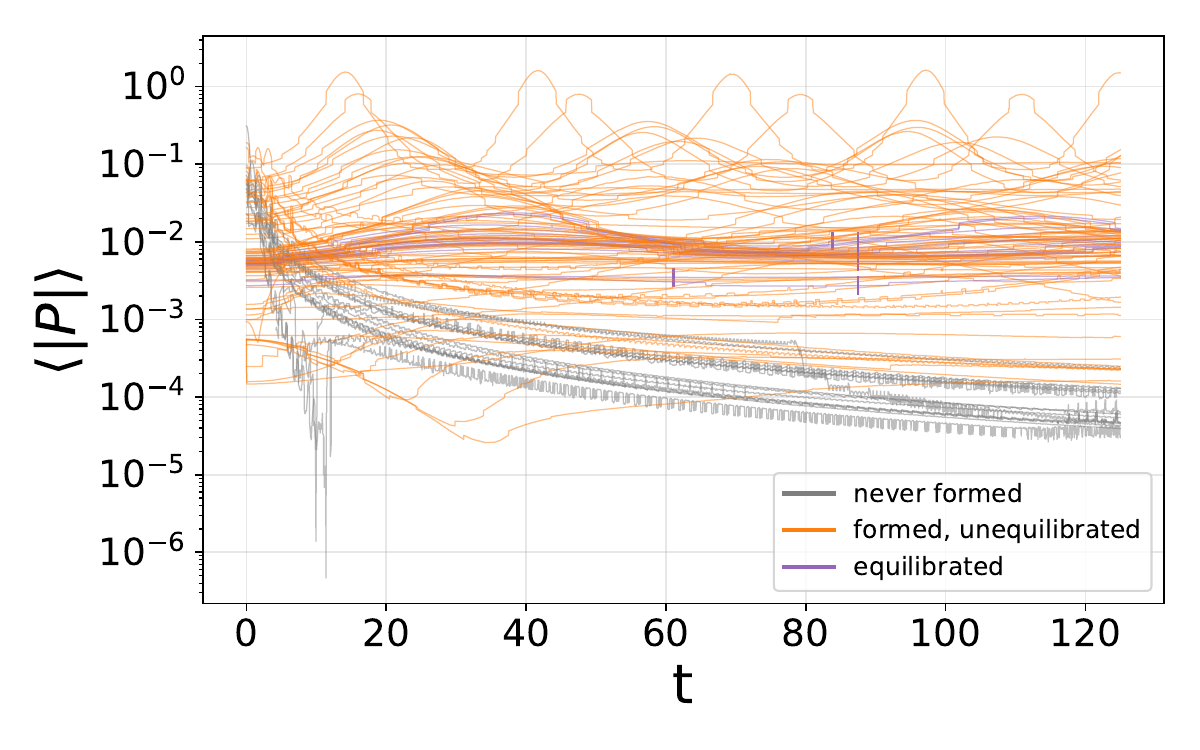}
\caption{\label{fig:pressure}%
Evolution of the average magnitude of local pressure over the bulk region by regime. Never-formed runs decay cleanly toward the zero-pressure free gas; formed runs settle onto a finite negative mean modulated by the breathing oscillation.}
\end{figure}

Table~\ref{tab:pstrata} resolves the pressure by stratum, once again showing a clear dichotomy in the system's behavior before and after droplet formation. The pre-formation transient carries the largest magnitudes (median $-0.078$; the LDA pressure in a compressing cloud far from saturation is strongly negative). Once a droplet exists, the mean settles onto the $-10^{-2}$ scale and the physics migrates into the oscillation. After cubic detrending, $\bar{P}(t)$ oscillates in phase with the bulk width in 86 of the 93 formed runs (median correlation $+0.76$), more negative as the droplet compresses, at the breathing period (median $T_P f_{\text{breathing}}=1.1$), while the bulk current activity runs at half that period (median $T_P/T_C=2.0$), as it must for the rectified $\sum_i \vert j_i\vert$; both period estimators are resolution-limited by $\Delta f = 1/t_{\text{max}}$. This is the pressure-channel image of the breathing mode of Ref.~\cite{Calderoli2026}. The oscillation is also why exponential fits to the pressure deviation fail where droplets exist: $\tau_P$ converges cleanly only in the dropletless strata ($14/14$ never-formed runs with median $r^2=0.91$; $8/9$ pre-formation transients with $r^2=0.77$), and essentially never after equilibration ($1/15$ runs with $r^2=0.01$) [Fig.~\ref{fig:pressure}]. Pressure decays only where there is no droplet; where a droplet forms, it breathes.

Equilibration itself has a clean pressure signature, and it is not the one of a relaxation picture. Pairing the two equilibrated strata run by run, the stage-window mean is statistically unchanged (median paired difference $0.0000$; $|\bar P|$ decreases in only 9 of 15 runs), while the oscillation amplitude halves: the within-window standard deviation of $\bar P(t)$ drops by almost half (medians $0.0016\to0.0009$). Equilibration damps the pressure oscillation at constant mean; it serves as the thermodynamic counterpart of the width-amplitude criterion by which equilibration was defined in Ref.~\cite{Calderoli2026}.

\subsection{Propagation of the prescription into the pressure}\label{sec:currents-pressure-results:propagation-to-pressure}

Sec.~\ref{sec:chemical-potential-results} established that the two implementations of the Petrov prescription differ by $17$--$20\%$ of the LHY chemical potential throughout the mean-field unstable regime. The pressure diagnostic inherits this ambiguity through $\delta P = n_1\,\delta\mu_1 + n_2\,\delta\mu_2 - \delta\varepsilon_{\mathrm{LHY}}$. The question then becomes how much of this prescription cost is propagated to the pressure computation. A conservative account of a first-order propagation bound for the $\mu$ channel alone, $n_{\mathrm{tot}}\,|\delta\mu|$, built per run from the measured bulk density and the measured implementation discrepancy of Sec.~\ref{sec:chemical-potential-results:prescription-cost}, already reaches a median $44\%$ of the measured late-time $\vert \bar P \vert$ across the 53 unstable homonuclear runs (the bound median is $0.0030$ against a measured $\vert \bar P \vert$ median of $0.0071$, and a partial compensation from the energy channel is disregarded).

The energy-density shift $\delta\varepsilon_{\mathrm{LHY}}$ does compensates part of this, since both terms move in the same direction; the point is that nothing protects the compensation. The two terms enter $\delta P$ with opposite signs and different density weights, and no identity bounds their difference: evaluated on the same bulk densities, the APP energy density is uniformly the more negative of the two, by a nearly constant $20.8\%$ of the LHY energy (median across the unstable-regime bulk records; interquartile range $20.4$--$20.8\%$). The compensation is real, but it is a circumstantial occurrence from the equation of state at these densities, not a structure one may rely on.

The conclusion is asymmetric between the two observables. For the chemical potential, the prescription choice is a $17$--$20\%$ correction on a quantity that is otherwise resolved to $10^{-8}$; large but bounded. For the pressure, whose equilibrium value is itself the small residual of the $\mu n$ and $\varepsilon$ terms, the prescription-induced shift is of the same order as the observable itself. Quantitative pressure statements in the mean-field unstable regime are therefore prescription-defined, and any reported droplet pressure should declare which implementation of the LHY integral it uses. The values reported in Sec.~\ref{sec:currents-pressure-results:bulk-pressure} are internally consistent (the NPP pressure evaluated with the NPP chemical potentials of the same simulation) which is what makes their stratified statistics, and in particular the equilibration signature, meaningful.

\section{Conclusions}\label{sec:conclusions}

We have carried out a systematic benchmark of the local chemical potential, the Noether currents, and the thermodynamic pressure of one-dimensional two-component droplets across 107 simulations, four analytical references, and the dynamical taxonomy of Ref.~\cite{Calderoli2026}. The three observables probe the LHY closure in three different ways: the chemical potential is the converged output of the LHY quadrature itself, the currents are built from the wavefunction phases and involve no closure at all, and the pressure is the small residual of the $\mu n$ and energy-density terms.

The central finding is the first quantitative analysis of the relative error introduced by different implementations of the Petrov prescription. The numerical version skips the modulationally unstable modes of the Bogoliubov integrand, while the analytical version takes the real part of the complex integral result. In the mean-field unstable regime for one-dimensional dynamics, they produce LHY chemical potentials that differ by a record-level median of $17.0\%$ of the simulated value ($16.6\%$ per run, $17$--$20\%$ across all dynamical strata). The discrepancy is systematic: the NPP magnitudes are uniformly smaller, $\mu_{\mathrm{sim}}\simeq0.84\,\operatorname{Re}\mu^{\mathrm{ESM}}$, and it is roughly $33$ times larger than the imaginary part whose neglect both procedures are meant to encode. Crucially, it does not relax: the relative discrepancy is as large after equilibration as during formation, because it is a property of the equation of state at droplet densities, not of the transient. These data should be incorporated in any future choice of regularization scheme for quantum droplets.

The accuracy hierarchy of the closed-form references is clearly established. Where the equation of state is exact and unambiguous, in the homonuclear mean-field stable regime, the production quadrature reproduces it at the $10^{-8}$ level. In the unstable regime the empirical per-species Petrov--Astrakharchik substitution overtakes the exact closed form as the best pooled reference precisely because the exact form, evaluated as its real part, pays the prescription systematic where the records concentrate, while remaining the most accurate expression in the diffuse strata where no droplet exists. For heteronuclear mixtures the mass-substituted closed form is competitive with the per-species substitution and both degrade monotonically with mass asymmetry, whereas the decoupled-limit formula of Ref.~\cite{Englezos2025}, even after the factor $3\sqrt{2}/2$ required for its internal consistency, is an extrapolation everywhere on this grid: its controlled degradation maps how far the simulated droplets sit from the density-locked, decoupled corner of parameter space in which it is exact.

The currents and pressure coherently carry the dynamics previously analyzed. The currents provide an LHY-independent verification channel: discrete continuity between the recorded densities and Noether currents holds at the same $10^{-8}$ level as the equation-of-state test, species locking is exact for co-located symmetric preparations and is broken in controlled ways by coupling and population asymmetry, and initially separated clouds pass through genuine counterflow during approach and merger. For heteronuclear mixtures the locking is partial and is governed primarily by geometry, near-complete for co-located preparations and counterflow-dominated for separated ones, with only a mild further tightening at equilibration. The corrected bulk pressure is negative in every run, its magnitude follows the $n^2$ equation-of-state density scale ($r=0.96$), and it does not decay where a droplet exists: exponential relaxation describes only the never-formed and pre-formation strata, while formed droplets sustain a finite negative mean about which the pressure oscillates in phase with the droplet width at the breathing period, the rectified current activity running at half that period, the pressure-channel image of the breathing mode of Ref.~\cite{Calderoli2026}. Equilibration has a sharp thermodynamic signature: it damps the pressure oscillation at constant mean, the counterpart of the width-amplitude criterion by which equilibration was defined dynamically.

The conclusion is asymmetric between the two observables. For the chemical potential, the prescription choice is a $17$--$20\%$ correction, whereas for the pressure, whose equilibrium value is itself a small residual, it is a systematic of the same order as the observable: a first-order bound on the propagated shift, $n_{\mathrm{tot}}\,|\delta\mu|$, already reaches $0.44$ of the measured bulk pressure at the median across the unstable runs, and the partial compensation by the energy-density shift is protected by no identity. Quantitative droplet thermodynamics in the mean-field unstable regime is therefore prescription-defined, and we suggest that published values state explicitly which implementation of the LHY integral they employ, as the values reported here do (the mode-omitting evaluation throughout, internally consistent between $\mu$ and $P$).

The work presented here delineates clear directions for future work. The LHY stabilization mechanism leading to quantum droplets in one dimension is fundamentally different from those in two and three dimensions, so our results should be complemented by investigations of the acurracy of different prescriptions in higher dimensional droplets. Having addressed the question raised in Ref.~\cite{Englezos2025} about the validity of discarding the imaginary part in one dimension, this matter remains open in 2D and 3D. In addition, the extension of numerical simulations for heteronuclear systems could assemble enough dynamical data to support the derivation of new analytical forms that better accommodate mass asymmetry.

\appendix

\section{Tanh--sinh Quadrature and Algorithm}
\label{sec:tanh-sinh-details}

The numerical evaluation of Eq.~\eqref{eq:mulhy-integral} employs adaptive tanh--sinh quadrature~\cite{TakahashiMori1974} with the substitution $k=\exp(\pi \sinh t/2)$, mapping $k\in(0,\infty)$ onto $t\in(-\infty,\infty)$. The quadrature discretizes the transformed integral with an initial step $h_0=0.44$ and proceeds by successive halvings: at refinement level $\ell$ the step is $h_\ell=h_0/2^{\ell}$ and the node count doubles, so the integration window in the transformed variable is the same at every level, $|t|\le 3$, corresponding to $k\in(1.5\times10^{-7},\,6.8\times10^{6})$. Refinement stops either at $\ell_{max}=14$ or when the sums of two consecutive levels agree to within an absolute tolerance $\varepsilon_{\mathrm{abs}}=10^{-20}$ or a relative tolerance $\varepsilon_{\mathrm{rel}}=10^{-20}$, whichever is satisfied first. These tolerances sit below the double-precision floor of the level-to-level differences, so the criterion never terminates the refinement early and every evaluation proceeds to the configured maximum depth of fourteen halvings, i.e.\ a final step $h_{14}\approx 2.7\times10^{-5}$. The quadrature therefore operates at a fixed resolution rather than a tolerance-limited one, which will be exploited as an invariant over the dataset. At each quadrature node $k$ the integrand involves the two Bogoliubov branches $\omega_\pm(k)$. When the discriminant in Eq.~\eqref{eq:bogo-R} is such that $d_-\equiv \omega_-^2 = \tfrac12\bigl(\epsilon_1^2+\epsilon_2^2-R\bigr)\le 0$, the lower branch would be imaginary; the algorithm treats such nodes by skipping the corresponding integrand contribution. This is the NPP implementation of the Petrov prescription.

The transformed integrand decays double-exponentially, so it is negligible outside a window of order unity in $t$, which is why the fixed window $|t|\le 3$ suffices. Because the window is identical at every refinement level, this truncation error is common to consecutive levels and therefore invisible to the convergence criterion; it must be, and here is, bounded independently. Lattice sites at which both densities fall below $10^{-20}$ are assigned a vanishing LHY contribution and skipped.

The total quadrature error then has two contributions: (i) the discretization error of the sum at the operating resolution, which the level comparison monitors and which is negligible at $h_{14}$; and (ii) the window-truncation error, which the level comparison cannot detect and bounded at a $\sim 10^{-6}$ level. These statements apply to the chemical-potential integrands, whose end-to-end accuracy is verified against the exact closed form in Sec.~\ref{sec:chemical-potential-results:prescription-cost}; the conditioning of the energy-density integrand is qualitatively different and is addressed below.

The pseudocode below summarizes the implementation of the quadrature for the LHY contributions:\\

\begin{centering}
Pseudocode
\end{centering}

\begin{itemize}
\item[] \textbf{Input:} $h_0$, $\ell_{\max}$,
        $\varepsilon_{\mathrm{abs}}$, $\varepsilon_{\mathrm{rel}}$,
        $n_1$, $n_2$.
\item[] \textbf{Evaluate} (at each site $i$ for each timestep $n$):
\item[(a)] If $n_{1,i}<10^{-20}$ and $n_{2,i}<10^{-20}$: return $0$.
\item[(b)] Initialize: $h \leftarrow h_0$;
           $S^{\mathrm{prev}}_X \leftarrow$ unset.
\item[(c)] For $\ell = 0, 1, \dots, \ell_{\max}$:
  \begin{itemize}
  \item[i.] $S_X \leftarrow 0$ for $X\in\{1,2,E\}$;
            \ $N_\ell \leftarrow 20\cdot 2^{\ell}$.
  \item[ii.] For $j=-N_\ell,\dots,N_\ell$: set $t\leftarrow jh$; if
             $|t|>3$, skip; compute $k$ and $\omega$ via
             $k=\text{exp}(\pi\text{sinh}t/2)$ and $\omega_{\pm} = \sqrt{(\epsilon_1^2+\epsilon_2^2\pm R)/2}$; if
             $\omega_-^2(k)\le 0$, skip (NPP); update
             $S_X \leftarrow S_X + w\,f_X(k;\,n_{1,i},n_{2,i})\,h$ for
             $X\in\{1,2,E\}$.
  \item[iii.] If $\ell\ge 3$ and $|n_i(h) - n_i(2h)|<\varepsilon_{\mathrm{abs}}$ or $|n_i(h)-n_i(2h)|<\varepsilon_{\mathrm{rel}}|n_i(h)|$, where $n_i(h)$ is $n_i$ for a given value of $h$, holds for the three sums:
              converged; exit.
  \item[iv.] $S^{\mathrm{prev}}_X \leftarrow S_X$;
             \ $h \leftarrow h/2$.
  \end{itemize}
\item[(d)] Return: $\Delta\mu^{\mathrm{LHY}}_\sigma = S_\sigma/(2\pi)$
           for $\sigma=1,2$.
\end{itemize}

The integration of the LHY component of the energy density by the algorithm described above, however, is complicated by matters of numerical stability. The zero-point integration of Eq.~\eqref{eq:elhy} is given by 
\begin{align}
&\varepsilon_{\mathrm{LHY}} = \int_0^{\infty}\frac{dk}{2\pi}\, f_E(k),\\
&f_E = \omega_+ + \omega_-
      - \frac{k^2}{2m_1} - \frac{k^2}{2m_2} - U_1 n_1 - U_2 n_2,
\label{eq:fE}
\end{align}
In $f_\sigma \equiv \partial f_E/\partial n_\sigma$ the density derivative cancels the free-particle contributions algebraically before any evaluation, so every intermediate is of order $U_\sigma n_\sigma$. In $f_E$ the cancellation is left to floating point. Measured per node at the window edge, including the quadrature weight $w\,h$, the round-off contribution is $O(10^{-13})$ for a chemical-potential integrand but $O(1)$ for the energy integrand. Accumulated over the fixed level-14 grid, this noise would dominate a naive evaluation of $\varepsilon_{\mathrm{LHY}}$, whose physical values are of order $-10^{-2}$ for the bulk densities of this dataset.

Rather than change the integral, we change its algebraic form: using the sum and product identities of the roots $\omega_\pm^2$ of the Bogoliubov characteristic polynomial, $f_E$ can be rewritten exactly so that all intermediates are of order $U_\sigma n_\sigma$, mirroring the conditioning of the derivative integrands, as described in Appendix B of Ref.~\cite{Calderoli2026}. All energy densities are therefore computed from the preexisting local densities and chemical potentials, thus carrying the same prescription as the chemical potentials.

\bibliographystyle{apsrev4-2}
\bibliography{references}

\end{document}